\PassOptionsToPackage{main=english}{babel}
\documentclass[twocolumn]{jetpl}
\inputencoding{utf8}
\usepackage[T1]{fontenc}
\usepackage{lmodern}
\usepackage{bm}
\usepackage{url}
\makeatletter
\bbl@cite@choice
\makeatother

\AddToHook{begindocument}[jetpl-compat]{\let\refname\relax}
\DeclareHookRule{begindocument}{jetpl-compat}{after}{babel}
\DeclareHookRule{begindocument}{jetpl-compat}{before}{jetpl}
\newcommand{\ii}{\mathrm{i}}
\newcommand{\Tr}{\operatorname{Tr}}
\begin{document}
\lat
\selectlanguage{english}
\title{Magnon-driven spin-flip transitions\\in a ferromagnetic insulator/superconductor hybrid}
\rtitle{Magnon-driven spin-flip transitions}
\author{Yaroslav V. Turkin\thanks{E-mail: yturkin@hse.ru}, Pavel L. Alekseev, Nataliya G. Pugach}
\rauthor{Y. V. Turkin, P. L. Alekseev, N. G. Pugach}
\address{HSE University, Moscow 101000, Russia}
\abstract{We theoretically predict that a strong magnetic proximity effect in a bilayer formed by an $s$-wave superconductor and a ferromagnetic insulator can induce a noticeable blockade of energy transfer from the precessing magnet to the superconductor. This blockade occurs when the magnon energy is comparable to the magnitude of the superconducting spectrum gap. Our self-consistent Keldysh--Usadel calculations predict a minimum in the power transferred to the superconductor relative to its normal-state value. To explain this minimum, we resolve the individual transitions underlying the peaks in the superconducting corrections to the transverse spin and spin-current susceptibilities. We show that the blockade originates in a series of magnon-driven spin-flip transitions through the subgap quasiparticle states that form the zero-energy peak in the interfacial density of states. These transitions drive a triplet spin current back toward the magnet, partially offsetting spin injection. We show how this effect can be detected in a ferromagnetic resonance experiment by measuring the narrowing of the resonance line in the superconducting state.}
\maketitle
\thispagestyle{plain}
\raggedbottom

\section{Introduction}
Combining magnonic devices with superconducting elements provides ways to manipulate magnetic excitations, spin currents, and dissipation. The large difference between the characteristic superconducting and magnetic frequencies makes their interaction nearly adiabatic at low temperatures in many hybrid structures. However, when the temperature approaches the superconducting transition, the order-parameter magnitude decreases and nonadiabatic effects can become significant even at microwave frequencies. Synthetic ferrimagnets and antiferromagnets provide access to higher magnetic frequencies, including the sub-terahertz and terahertz ranges \cite{hintermayr2023terahertz,zheng2024subterahertz}. The interaction between superconducting and magnetic dynamics also appears in vortex--magnon coupling \cite{bespalov2014magnon,dobrovolskiy2025moving} and in the coupling of magnons to superconducting collective modes \cite{karabassov2026hybrid,silaev2020higgs,lu2022higgs}.

At precession energies $\hbar\Omega\sim2\Delta$, the spin response can depend strongly on frequency. Here $\Delta$ is the order-parameter magnitude. Interfacial exchange drives spin transfer and can modify the superconducting state.

At frequencies well below the pair-breaking threshold, thermal quasiparticles provide a dissipative spin-transfer channel. Their population decreases on cooling, which can reduce the additional magnetic damping. Finite-frequency spin susceptibility and spin pumping have been studied within quasiclassical theory \cite{silaev2020finite,silaev2020large}, and the influence of the pair-breaking threshold was established microscopically \cite{kato2019microscopic}. Self-consistent descriptions have also been developed for thin ferromagnetic-insulator/superconductor/ferromagnetic-insulator structures \cite{simensen2021pumping} and metallic ferromagnet/superconductor multilayers \cite{montiel2023injection}.

Interfacial exchange also modifies the equilibrium superconducting state \cite{bergeret2004induced,seleznyov2024inverse,seleznev2025dos,yagovtsev2021inverse}. Precession can further suppress the superconducting order parameter and drive the quasiparticle distribution out of equilibrium. By nonadiabatic response we mean the finite-frequency response beyond the quasistatic approximation. Its dependence on the precession amplitude is a separate source of nonlinearity.

The resulting spin response therefore depends on both the proximity-modified spectrum and the driven quasiparticle occupations. This response also enters the superconducting feedback on magnetic modes \cite{bobkova2022magnon,turkin2026conversion}.

Here we extend our earlier low-frequency, weak-proximity treatment~\cite{turkin2023spin} to precession energies comparable to the superconducting pairing scale, retaining spin-dependent reflection to all orders in the spin-mixing angle. In the weak-proximity regime considered in Ref.~\cite{turkin2023spin}, the interfacial density of states has no peak at zero energy. Ojajärvi \textit{et al.}~\cite{ojajarvi2021battery} showed how magnon-driven transitions in a spin-split quasiparticle spectrum can give rise to spin accumulation. In the regime studied here, magnetic proximity produces a band of subgap states with a pronounced zero-energy peak 

. Nonadiabatic spin pumping drives the quasiparticle distribution out of equilibrium and induces spin flips within this peak. We show that these transitions generate a triplet spin current back toward the magnet, partially compensating spin injection and narrowing the ferromagnetic resonance line. We quantify this reduction for a diffusive aluminum film.

\section{Model}
\begin{figure}[tbp]
\centering
\includegraphics[width=\linewidth]{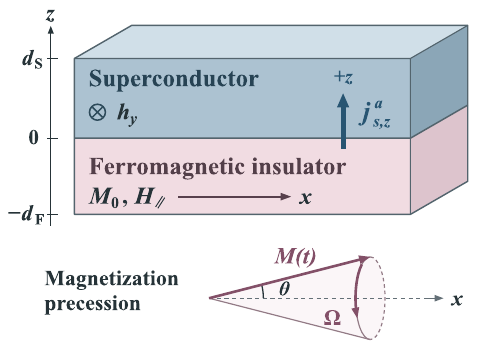}\par
\caption{Fig.~\thefigure. Geometry of the FMI/SC bilayer. The equilibrium magnetization and static field lie along $x$, and the alternating field $h_y$ points into the drawing plane. The arrow defines positive spin-current flow along $+z$; $a$ labels its spin polarization. Below: circular precession of $\bm M(t)$ about $x$ with cone angle $\theta$ and angular frequency $\Omega$.}
\label{fig:bilayer}
\end{figure}

In the ferromagnetic insulator/superconductor (FMI/SC) bilayer in Fig.~\ref{fig:bilayer}, the interface lies at $z=0$ and the SC occupies $0<z<d_S$. A transverse microwave field drives the uniform ferromagnetic resonance (FMR) about the in-plane static field along the $x$-axis. We treat the interfacial magnetization as a single macrospin.
For circular precession at angular frequency $\Omega$ and cone angle $\theta$, the magnetization is %
$\bm M(t)=M_s\cos\theta\,\hat{\bm x}+\bm M_\perp e^{-i\Omega t}+\bm M_\perp^*e^{i\Omega t}$, with $\bm M_\perp=\tfrac12 M_s\sin\theta\,(\hat{\bm y}+i\hat{\bm z})$. The macrospin obeys the Landau--Lifshitz--Gilbert equation,
\begin{equation}\label{main:llg}
\begin{aligned}
 \dot{\bm M}={}&-\gamma\mu_0\bm M\times
 \bigl[H_0\hat{\bm x}+h_y(t)\hat{\bm y}\bigr]\\
 &+\frac{\alpha_0}{M_s}\bm M\times\dot{\bm M}
 +\frac{\gamma}{d_F}\bm J_s .
\end{aligned}
\end{equation}
Here $H_0$ and $h_y(t)$ are the static and microwave fields, $\gamma>0$ is %
the gyromagnetic ratio, $\alpha_0$ is the intrinsic Gilbert damping, and $d_F$ is the FMI thickness. $\bm J_s$ is the spin current %
into the SC. Spin-dependent reflection polarizes the spin flux perpendicular to the instantaneous $\bm M(t)$.

We describe the dynamics of the diffusive superconductor using the quasiclassical Keldysh Green function. For circular precession, the FMI magnetization rotates uniformly about $x$ at angular frequency $\Omega$. It is therefore convenient to describe the electronic response in a spin frame rotating with the magnetization~\cite{montiel2023injection}. In this frame, the magnetization is fixed at $\bm M'=M_s(\cos\theta,\sin\theta,0)$, and the singlet order parameter is invariant under the spin rotation.

The steady-state Green function in the rotating frame depends only on the time difference, \mbox{$\hat g'(t_1-t_2)=\hat U^\dagger(t_1)\hat g(t_1,t_2)\hat U(t_2)$}, where $\hat U(t)=\exp[-i\Omega t\hat\sigma_x/2]$. Fourier transformation with respect to $t_1-t_2$ gives the stationary Keldysh--Usadel equation
\begin{equation}\label{main:usadelrf}
 \hbar D\,\partial_z\!\left(\check g'\partial_z\check g'\right)
 +i[\check{\mathcal H}',\check g']=0,\qquad (\check g')^2=\check 1 .
\end{equation}
Here $D$ is the diffusion coefficient. Hats denote matrices in Nambu--spin space, and checks also include Keldysh space. We use $\tau_i$ and $\sigma_a$ for the Pauli matrices in Nambu and spin space, respectively, with $\tau_0=\sigma_0=1_2$. In the basis $\Psi=(\psi_\uparrow,\psi_\downarrow,\psi_\uparrow^\dagger,\psi_\downarrow^\dagger)^T$, we have $\hat\tau_3=\tau_3\otimes\sigma_0$ and $\hat\sigma_a=\operatorname{diag}(\sigma_a,-\sigma_a^*)$ (Supplemental Material, Sec.~\ref{si:model}).

The rotation shifts two spin sectors in energy by $\pm\hbar\Omega/2$. Including the coupling to an equilibrium reservoir, the retarded, advanced, and Keldysh components of $\check{\mathcal H}'$ are
\begin{equation}
\begin{aligned}
 \hat{\mathcal H}^{\prime R,A}
 &=(E\pm i\Gamma)\hat\tau_3+\hat\Delta(z)
 +\frac{\hbar\Omega}{2}\hat\tau_3\hat\sigma_x,\\
 \hat{\mathcal H}^{\prime K}
 &=2i\Gamma\hat\tau_3\hat h_b'(E).
\end{aligned}
\end{equation}
Here $E$ is the rotating-frame energy and $\hat\Delta(z)$ is the singlet pairing matrix. The reservoir coupling $\Gamma$ broadens the spectrum~\cite{dynes1978broadening} and allows the quasiparticle distribution to relax toward the transformed reservoir distribution $\hat h_b'(E)$. %
For spin projection $\pm\hbar/2$ along $x$, the reservoir distribution is $h'_{b,\pm}(E)=\tanh[(E\pm\hbar\Omega/2)/(2k_BT)]$. 
We neglect orbital coupling and bulk spin relaxation due to spin--orbit and magnetic-impurity scattering, assuming $\Omega\tau_s\gg1$ near the response maximum, where $\tau_s$ is the corresponding bulk spin-relaxation time.

Interfacial exchange acts through spin-dependent reflection, described by the full non-perturbative boundary condition with spin-mixing angle $\phi$ \cite{eschrig2015general}. The free surface carries no matrix current:
\begin{equation}
 \left.\check g'\partial_z\check g'\right|_0
 =\eta\mathcal B_\phi[G,K],\qquad
 \left.\partial_z\check g'\right|_{d_S}=0.
\end{equation}

Here $G=\check g'|_0$, 
$K=\operatorname{diag}(\hat\kappa',\hat\kappa')$, and $\hat\kappa'=\hat\tau_3\bm M'\cdot\hat{\bm\sigma}/M_s$. Reflection is instantaneous, with the same spin-mixing angle $\phi$ in all channels. The full reflection functional $\mathcal B_\phi[G,K]$ is given in Eqs.~\eqref{si:fullboundary} and~\eqref{si:boundarymatrices} of the Supplemental Material. For a spherical Fermi surface, $\eta=e^2k_F^2/h(4\pi\sigma_N)$ $\eta=G_qk_F^2/(4\pi\sigma_N)$, where $G_q=e^2/h$ is the conductance quantum per spin and %
Here $\sigma_N=2e^2N_0D$ is the normal-state conductivity of the film, $N_0$ is the normal density of states per spin and $k_F$ is the Fermi wave number. 

At each drive frequency $f=\Omega/(2\pi)$, the nonequilibrium Keldysh function determines the stationary order parameter $\Delta(z,f)$ through
\begin{equation}
 \Delta(z)=\frac{\lambda}{8}\int_{-E_D}^{E_D}dE\,
 [g^{\prime K}_{14}(z,E)-g^{\prime K}_{23}(z,E)],
\end{equation}
where $\lambda$ is the dimensionless pairing constant and $E_D$ is the Debye cutoff. In the Nambu basis defined above, $g^{\prime K}_{14}$ and $g^{\prime K}_{23}$ are the opposite-spin elements of the anomalous block. Their difference selects the singlet component.

At the interface ($z=0$), the induced magnetization is $\bm{\mathcal M}(t)=\mathcal M_\parallel\hat{\bm x}+\bm{\mathcal M}_\perp e^{-i\Omega t}+\bm{\mathcal M}_\perp^*e^{i\Omega t}$. Its amplitudes follow from the laboratory-frame Green function:
\begin{subequations}\label{main:magnetization}
\begin{align}
 \mathcal M_\parallel
 &=\frac{g_L\mu_B N_0}{16}\int dE\,
 \Tr\!\left[\hat\tau_3\hat\sigma_x\hat g^K_0(0,E)\right],\label{main:longitudinal}\\
 \bm{\mathcal M}_\perp
 &=\frac{g_L\mu_B N_0}{16}\int dE\,
 \Tr\!\left[\hat\tau_3\hat{\bm\sigma}\,\hat g^K_\Omega(0,E)\right].\label{main:transverse}
\end{align}
\end{subequations}
The longitudinal component excludes the static Pauli background. The transverse response is defined by $\bm{\mathcal M}_\perp=\chi_+(\Omega)\bm M_\perp$ and can depend on the cone angle. The trace is over Nambu and spin indices~\cite{amundsen2020thesis} (Supplemental Material, Sec.~\ref{si:observables}).

The spin current into the SC is $\bm J_s(t)=J_{s,\parallel}\hat{\bm x}+\bm J_{s,\perp}e^{-i\Omega t}+\bm J_{s,\perp}^*e^{i\Omega t}$. Its amplitudes follow from the rotating-frame boundary condition:
\begin{subequations}\label{main:interfacecurrent}
\begin{align}
 J_{s,\parallel}
 &=\frac{\hbar N_0D\eta}{16}\int dE\,
 \Tr\!\left[\hat\sigma_x\bigl(\mathcal B_\phi[G,K]\bigr)^K\right],\\
 \bm J_{s,\perp}
 &=\frac{\hbar N_0D\eta}{32}(\hat{\bm y}+i\hat{\bm z})\notag\\
 &\quad\times\int dE\,\Tr\!\left[(\hat\sigma_y-i\hat\sigma_z)
 \bigl(\mathcal B_\phi[G,K]\bigr)^K\right].\label{main:currenttransverse}
\end{align}
\end{subequations}

\begin{figure*}[tp]
\centering
\includegraphics[width=160mm]{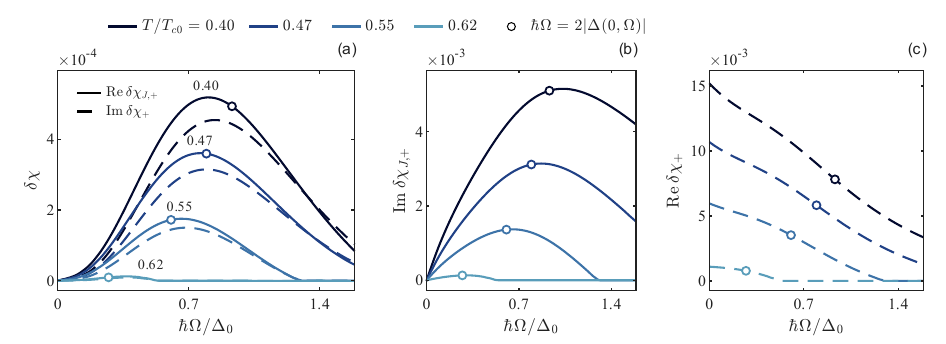}
\caption{Fig.~\thefigure. Superconducting corrections to the interfacial spin-current susceptibility $\delta\chi_{J,+}$ and magnetization susceptibility $\delta\chi_+$, defined in Eq.~\eqref{main:excess}. Panel (a) compares $\operatorname{Re}\delta\chi_{J,+}$ (solid) with $\operatorname{Im}\delta\chi_+$ (dashed). Panels (b) and (c) show $\operatorname{Im}\delta\chi_{J,+}$ and $\operatorname{Re}\delta\chi_+$, respectively. Darker shades indicate lower temperatures. Open circles mark $\hbar\Omega=2|\Delta(0,\Omega)|$ at each temperature. In (a) they are shown on the solid curves. At frequencies where the film is normal ($\Delta=0$), both corrections vanish by definition. Here $E_{\rm Th}/\Delta_0=0.81$ ($E_{\rm Th}=\hbar D/d_S^2$), $\eta d_S=7.6$, $\phi=0.075$, and $\Gamma/\Delta_0=0.0089$.}
\label{fig:peak}
\end{figure*}

Even when the magnetic proximity effect is strong, we can obtain analytical expressions for the transverse dynamics of the superconductor by linearizing about its spatially nonuniform stationary state. We start from the collinear solution $\check g_0(z,E)$ and expand the Keldysh--Usadel equation and the reflection boundary condition to first order in the precession angle $\theta$, retaining the full dependence on the spin-mixing angle $\phi$.

Absorption of a quantum $\hbar\Omega$ raises the spin projection along $x$ from $-\hbar/2$ to $+\hbar/2$, connecting the energies $E_i=E-\hbar\Omega/2$ and $E_f=E+\hbar\Omega/2$. Inside the film, the resulting transverse correction obeys the linearized Usadel equation
\begin{equation}\label{main:linear}
\begin{aligned}
 &\hbar D\,\partial_z\!\left(
 \check g_{0,f}\,\partial_z\delta\check g_\perp
 +\delta\check g_\perp\,\partial_z\check g_{0,i}\right)\\
 &\quad+i\left(\check{\mathcal H}_{0,f}\delta\check g_\perp
 -\delta\check g_\perp\check{\mathcal H}_{0,i}\right)=0 .
\end{aligned}
\end{equation}

The solution of Eq.~\eqref{main:linear} can be expressed in terms of the retarded cooperon $\mathcal C^R$ and the spin diffuson $\mathcal D$ (see Sec.~\ref{si:linear} of the Supplemental Material~\cite{supplemental}):
\begin{subequations}\label{main:amplitudes}
\begin{equation}\label{main:amplitudesR}
\begin{aligned}
 \delta\hat g_\perp^R(z)&=-\mathcal C^R(z,0)j_1^R\\[-2pt]
 &\quad\times\left[\tau_3\sinh\tfrac{\alpha_f+\alpha_i}{2}
       +i\tau_2\cosh\tfrac{\alpha_f+\alpha_i}{2}\right]\otimes s_+,
\end{aligned}
\end{equation}
\begin{equation}\label{main:amplitudesH}
\begin{aligned}
 \delta\hat h_\perp(z)&=-(h_f-h_i)\mathcal D(z,0)j_1^h\\[-2pt]
 &\quad\times\left[\tau_0\cosh\tfrac{\alpha_f-\alpha_i^*}{2}
       -\tau_1\sinh\tfrac{\alpha_f-\alpha_i^*}{2}\right]\otimes s_+ .
\end{aligned}
\end{equation}
\end{subequations}
Precession perturbs both the quasiparticle spectrum and the spin distribution at the interface. The cooperon $\mathcal C^R(z,0)$ describes how the spectral perturbation driven by $j_1^R$ propagates to depth $z$, while the diffuson $\mathcal D(z,0)$ describes how the spin distribution there responds to $j_1^h$.

In the time-reversed hole basis, the stationary retarded block at $E_a$ is $\tau_3\cosh\alpha_a(z)+i\tau_2\sinh\alpha_a(z)$, with $a=i,f$ and $h_a=\tanh(E_a/2k_BT)$. The operator $s_+=(\sigma_y+i\sigma_z)/2$ raises the spin along $x$.

In the trajectory picture, the cooperon pairs amplitudes that traverse the same scattering path in opposite directions, while the diffuson pairs amplitudes that traverse it in the same direction~\cite{feigelman2000keldysh,tikhonov2018microwaves}. In the film, the two propagators obey
\begin{equation}\label{main:scalar}
\begin{aligned}
 [-\partial_z^2+k_R^2(z)]\mathcal C^R(z,z')&=\delta(z-z'),\\
 [-\partial_z^2+k_h^2(z)]\mathcal D(z,z')&=\delta(z-z').
\end{aligned}
\end{equation}
The local stationary spectrum and its gradients determine $k_R^2(z)$ and $k_h^2(z)$. At the FMI interface, the propagators satisfy
\begin{equation}\label{main:linearboundary}
\begin{aligned}
 \partial_z\mathcal C^R(0,z')&=b^R\mathcal C^R(0,z'),\\
 \partial_z\mathcal D(0,z')&=b^h\mathcal D(0,z').
\end{aligned}
\end{equation}
Here $b^R$ and $b^h$ describe the interfacial response to the electronic perturbation at fixed magnetization. Both derivatives vanish at the free surface $z=d_S$. The bulk coefficients are given in Eq.~\eqref{si:tbulk} of the Supplemental Material and the boundary coefficients and sources in Eq.~\eqref{si:tboundary}.

\paragraph*{Numerical Solution.}
At each $T$ and $f$ we solve the spectral Usadel equation~\cite{usadel1970diffusion,belzig1999quasiclassical} in the Riccati parametrization~\cite{amundsen2016general} together with the kinetic equation for the distribution~\cite{ouassou2018voltage} (Supplemental Material, Eq.~\eqref{si:eq:kinetic}), updating $\Delta(z,f)$ to self-consistency. For the normal reference we set $\Delta=0$ at the same temperature, frequency, and interface parameters. For the transition map in Fig.~\ref{fig:kernel} we evaluate the small-cone response with this driven profile. We also calculate it with the zero-drive profile at the same temperature.

The diffusive Al film has $d_S=100\,\mathrm{nm}$, $T_{c0}=1.2\,\mathrm K$, and $D=2.25\times10^{-3}\,\mathrm{m^2\,s^{-1}}$. For comparison, Wolf \textit{et al.} measured $T_c=1.55\,\mathrm K$ and $D=2.04\times10^{-3}\,\mathrm{m^2\,s^{-1}}$ in EuS/Al~\cite{wolf2014eus}. With $\lambda=0.21138$ and $E_D=100k_BT_{c0}$, the zero-temperature bulk gap corresponds to $\Delta_0/h=44.1$~GHz. We take $N_0=1.07354\times10^{47}\,\mathrm{J^{-1}\,m^{-3}}$, $k_F=1.75\times10^{10}\,\mathrm{m^{-1}}$, $g_L\simeq2$, and $\Gamma=2.60\times10^{-25}\,\mathrm J$. The spin-mixing and cone angles are $\phi=0.075$ and $\theta=8^\circ$. The magnetization $M_s=10^3\,\mathrm{A\,m^{-1}}$ sets the response normalization (Supplemental Material, Sec.~\ref{si:model}).

\section{Results and discussion}
\leavevmode{}To investigate the superconducting response to spin pumping, we compare the interfacial magnetization and spin-current susceptibilities with their normal-state values at the same temperature, precession frequency, and cone angle. Figure~\ref{fig:peak} shows the resulting differences,
\begin{equation}\label{main:excess}
 \delta\chi_+=\chi_+^{\mathrm{SC}}-\chi_+^{\mathrm N},\qquad
 \delta\chi_{J,+}=\chi_{J,+}^{\mathrm{SC}}-\chi_{J,+}^{\mathrm N}.
\end{equation}

In either state, the dimensionless spin susceptibility $\chi_+$ and spin-current susceptibility $\chi_{J,+}$ relate the transverse amplitudes of the induced magnetization and spin current to the circular component $\bm M_\perp$ of the FMI magnetization through
\[
 \bm{\mathcal M}_\perp=\chi_+\,\bm M_\perp,\qquad
 \bm J_{s,\perp}=\frac{\sqrt{\hbar D\Delta_0}}{g_L\mu_B}\,
                 \chi_{J,+}\,\bm M_\perp .
\]

For the film parameters in Fig.~\ref{fig:peak}, the stationary interfacial DOS %
has a central subgap peak due to spin-dependent reflection~\cite{seleznyov2024inverse,seleznev2025dos} [Supplemental Material, Fig.~\ref{si:g0comparison}]. The similar peaks in Fig.~\ref{fig:peak}(a) reflect the exchange contribution to the spin current, which is proportional to $\bm M\times\bm{\mathcal M}$. For circular precession, this gives a term $4\eta\sqrt{\hbar D/\Delta_0}\tan(\phi/2)\cos\theta\,\operatorname{Im}\delta\chi_+$ in $\operatorname{Re}\delta\chi_{J,+}$. At $T/T_{c0}=0.40$ it accounts for about $90\%$ of the peak height in $\operatorname{Re}\delta\chi_{J,+}$ near $\hbar\Omega/\Delta_0\simeq0.8$.

\begin{figure*}[tp]
\centering
\includegraphics[width=16cm]{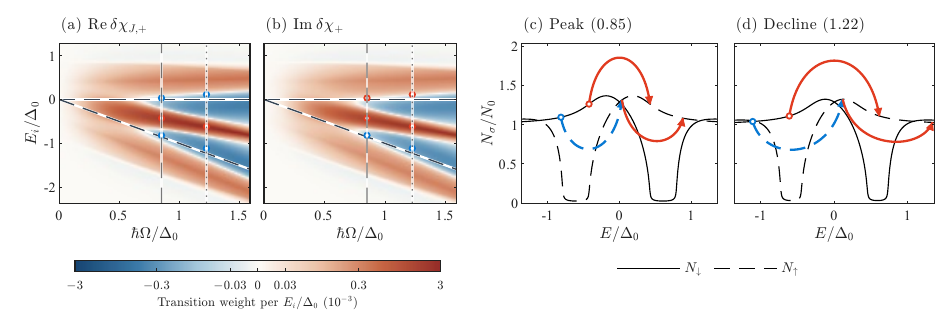}
\caption{Fig.~\thefigure. Spin-flip transitions contributing to the small-cone interfacial response at $T/T_{c0}=0.40$, with $E_f=E_i+hf$. (a,b) Signed transition weights per unit $E_i/\Delta_0$ for $\operatorname{Re}\delta\chi_{J,+}$ and $\operatorname{Im}\delta\chi_+$, respectively, including the occupation difference. The maps share a nonlinear color scale. Positive weight in (a) contributes to a reduction in axial spin injection relative to the normal state. Dashed lines bound the zero-temperature occupation window. Circles mark selected initial energies. (c,d) Interfacial $N_\downarrow$ (solid) and $N_\uparrow$ (dashed) at 37.5 and 54~GHz. Each arrow spans $hf$. Red and blue arrows denote positive and negative weight in (b). The lower arrows meet schematically in the subgap peak.}
\label{fig:kernel}
\end{figure*}

For circular precession the singlet order parameter is invariant under spin rotation. Its self-consistent value can change from one drive frequency to the next, but it is constant during each cycle. The transverse electronic magnetization can still acquire a phase shift relative to the drive. This distinguishes the response studied here from the excitation of a superconducting collective mode \cite{silaev2020higgs,lu2022higgs,karabassov2026hybrid}.

At the lowest temperature shown, $\operatorname{Re}\chi_+$ has a broad maximum, while $\operatorname{Im}\chi_+$ is negative and grows in magnitude across the frequency range. The real part of the superconducting correction decreases with frequency [Fig.~\ref{fig:peak}(c)]. As $T/T_{c0}$ increases from $0.40$ to about $0.62$, the peak in $\operatorname{Im}\delta\chi_+$ weakens and shifts to lower frequencies [Fig.~\ref{fig:peak}(a), dashed curves]. At the two higher temperatures, the superconducting contribution vanishes within the frequency range shown, while the normal-state spin response remains finite.

Thermal broadening reduces the occupation contrast for transitions across the Fermi level, and the decreasing gap shifts the subgap spectrum. Both effects enter the small-cone response through the occupation difference and the spectral kernels (Supplemental Material~\cite{supplemental}, Sec.~\ref{si:linear}),
\begin{subequations}
\begin{equation}\label{main:pairresponse}
\begin{aligned}
 \operatorname{Im}\delta\chi_+(\Omega)
 &=\int_{-\infty}^{\infty}dE_i\,\bigl[n_F(E_i)-n_F(E_f)\bigr]\\
 &\quad\times\bigl[K_{M,S}(E_i,E_f)-K_{M,N}(E_i,E_f)\bigr],
\end{aligned}
\end{equation}
\begin{equation}\label{main:currentpairresponse}
\begin{aligned}
 \operatorname{Re}\delta\chi_{J,+}(\Omega)
 &=\int_{-\infty}^{\infty}dE_i\,\bigl[n_F(E_i)-n_F(E_f)\bigr]\\
 &\quad\times\bigl[K_{J,S}(E_i,E_f)-K_{J,N}(E_i,E_f)\bigr].
\end{aligned}
\end{equation}
\end{subequations}
Here $n_F$ is the Fermi function, with $h_f-h_i=2[n_F(E_i)-n_F(E_f)]$. Taking the spin traces in Eqs.~\eqref{main:transverse} and~\eqref{main:currenttransverse} gives the two kernels
\begin{equation}\label{main:magkernel}
\begin{aligned}
 K_{M,S}=C_M\operatorname{Im}\!\bigg[&
 \sinh\tfrac{\alpha_f+\alpha_i}{2}\,\mathcal C^R j_1^R\\
 &-2\cosh\tfrac{\alpha_f+\alpha_i^*}{2}\,\mathcal D j_1^h\bigg],
\end{aligned}
\end{equation}
\begin{equation}\label{main:currentkernel}
 K_{J,S}=C_M\xi_0\operatorname{Re}\!\big[
 b^R-b^h+\mathcal C^R(j_1^R)^2+4\mathcal D(j_1^h)^2\big].
\end{equation}
Here $C_M=g_L\mu_B N_0/(2M_s)$, $\xi_0=\sqrt{\hbar D/\Delta_0}$, and both propagators are evaluated at the interface $(0,0)$.

\begin{figure*}[t]
\centering
\includegraphics[width=160mm]{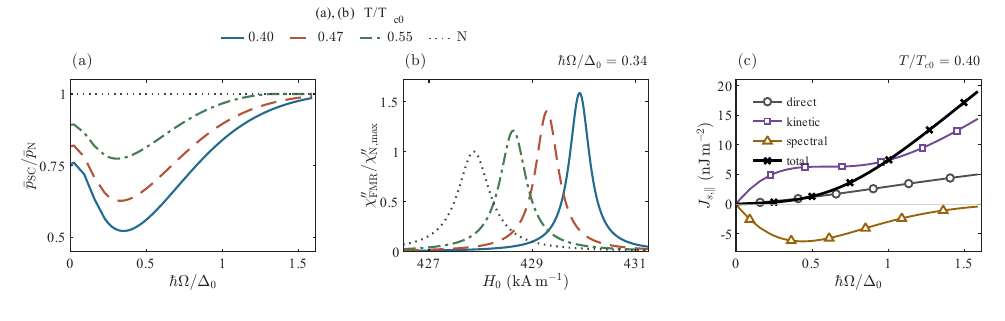}
\caption{Fig.~\thefigure. (a) Mean power per unit area transferred to the superconducting film, normalized to its normal-state value, as a function of frequency. (b) Field-swept FMR absorption at $\hbar\Omega/\Delta_0=0.34$, normalized to the normal-state peak. (c) Direct (circles), kinetic (squares), and spectral (triangles) contributions to the axial dc spin current at $T/T_{c0}=0.40$. The solid black line with crosses shows their sum.}
\label{fig:fourpanelpreview}
\end{figure*}

The first term in Eq.~\eqref{main:magkernel} describes the spectral response of the triplet correlations, and the second describes the change in the transverse spin distribution. These two contributions should be considered together. For each spin flip, the spectrum at the initial and final energies determines how strongly the change in the distribution contributes to the response. At finite cone angle, the distribution can in turn modify the spectrum through the self-consistent gap. The same two contributions enter the spin-current kernel~\eqref{main:currentkernel}, but here each boundary source appears twice, first in driving the electronic response and again in the spin current it produces. The remaining term, $b^R-b^h$, describes spin transferred directly upon reflection with the electronic Green function held fixed. In the normal metal this term recovers the spin-mixing factor $4\eta\sin^2(\phi/2)$ for injection along the precession axis.

Figure~\ref{fig:kernel} shows which spin-flip transitions account for the rise and fall of the magnetization and spin-current peaks in Fig.~\ref{fig:peak}(a). Both peaks arise from magnon absorption. Each arrow represents the absorption of one magnon of energy $\hbar\Omega$, which takes a quasiparticle from a spin-down state at $E_i$ to a spin-up state at $E_f=E_i+\hbar\Omega$. On the rising side of both peaks, positive weight builds up for transitions within the gap. Near the maxima, the upper red arrow in Fig.~\ref{fig:kernel}(c) connects opposite shoulders of the central subgap peak, from $E_i=-\hbar\Omega/2$ to $E_f=+\hbar\Omega/2$. This spin flip carries the largest positive weight per unit energy in both $\operatorname{Im}\delta\chi_+$ and $\operatorname{Re}\delta\chi_{J,+}$.

As $\hbar\Omega/\Delta_0$ increases beyond the maxima, the lower arrows in Fig.~\ref{fig:kernel}(d) illustrate schematically how the central peak comes to mediate transfer between the two continua. One spin flip takes a quasiparticle from the lower continuum into the peak. A second spin flip takes a quasiparticle from an occupied state in the peak into the upper continuum. Together, these two one-magnon transitions link the continua through the subgap states. Between panels (c) and (d), the integrated positive weight changes little, while the negative weight of these paired transitions grows in magnitude. This is why the two responses begin to fall even though spin flips within the gap still make a substantial positive contribution. At $T/T_{c0}=0.40$, the small-cone peak in $\operatorname{Im}\delta\chi_+$ shifts from 45.6~GHz with the equilibrium gap to 37.5~GHz with the gap calculated self-consistently for $8^\circ$ precession. The decline persists with either profile.

The spin response can peak even at weak proximity coupling~\cite{turkin2023spin}. In the spin-degenerate BCS limit, coherence factors suppress pair creation at threshold~\cite{kato2019microscopic}. To first order in $\phi$, our reflection condition reduces to that of Ojajärvi \textit{et al.}~\cite{ojajarvi2021battery}. Their thin-film model has a uniform exchange field. Spin--orbit relaxation broadens the split bands, providing subgap states for process~III in their Fig.~3(a). We retain spatial variations~\cite{silaev2020finite} and all orders in $\phi$. The central subgap peak forms even at zero drive without bulk spin relaxation [Supplemental Material, Fig.~\ref{si:g0comparison}].

Averaging $\bm M(t)\cdot\bm J_s(t)=0$ over one cycle gives $M_s\cos\theta\,J_{s,\parallel}=-2\operatorname{Re}(\bm M_\perp^*\cdot\bm J_{s,\perp})$. Thus the in-phase transverse current determines the axial dc current. Each absorbed magnon transfers energy $\hbar\Omega$ and angular momentum $\hbar$, giving the mean power transferred to the SC per unit area, $\bar p_{\rm SC}=\Omega J_{s,\parallel}$~\cite{ojajarvi2021battery}. Averaging the Landau--Lifshitz--Gilbert equation~\eqref{main:llg} over one precession period gives the total absorbed microwave power per unit area,
\begin{equation}\label{main:fmrpower}
 \bar p_{\rm mw}=\frac{\alpha_0 M_s d_F}{\gamma}\,\Omega^2\sin^2\theta
 +\bar p_{\rm SC},
\end{equation}
where the first term is the intrinsic Gilbert loss in the magnetic film.

The same interfacial spin current enters Eq.~\eqref{main:llg} through its transverse component. Substituting the spin-current susceptibility $\chi_{J,+}$ into the linearized LLG equation gives the resonance frequency $\Omega_{\rm FMR}$ at field $H_0$ and the full width at half maximum $\Delta H$ of a field sweep at fixed $\Omega$,
\begin{subequations}
\begin{align}
 \Omega_{\rm FMR}
 &=\gamma\mu_0 H_0-\frac{\gamma\,\xi_0\Delta_0}{g_L\mu_B d_F}\,
 \operatorname{Im}\chi_{J,+}(\Omega_{\rm FMR}),\label{main:fmrfrequency}\\
 \Delta H
 &=\frac{2\alpha_0\Omega}{\gamma\mu_0}
 -\frac{2\xi_0\Delta_0}{\mu_0 g_L\mu_B d_F}\,
 \operatorname{Re}\chi_{J,+}(\Omega).\label{main:fmrlinewidth}
\end{align}
\end{subequations}
The imaginary part of the spin-current susceptibility shifts the resonance, while its real part sets the interfacial contribution to the linewidth. A positive $\operatorname{Re}\delta\chi_{J,+}$ therefore narrows the FMR line relative to the normal state at the same drive frequency.

Figure~\ref{fig:fourpanelpreview} relates the spin current and transferred power to the FMR linewidth at $T/T_{c0}=0.40$, $0.47$, and $0.55$. At $T/T_{c0}=0.40$, the minimum in $\bar p_{\rm SC}/\bar p_{\rm N}$ [Fig.~\ref{fig:fourpanelpreview}(a)] corresponds to a 48\% reduction in both transferred power and injected spin current, since $\bar p_{\rm SC}/\bar p_{\rm N}=J_{s,\parallel}^{\rm SC}/J_{s,\parallel}^{\rm N}$ by Eq.~\eqref{main:fmrpower}. As the frequency increases, the difference $J_{s,\parallel}^{\rm N}-J_{s,\parallel}^{\rm SC}$ continues to grow, but the normal-state current grows faster in relative terms. The fractional suppression therefore peaks near $\hbar\Omega/\Delta_0=0.34$, well before the current difference reaches its maximum near $0.80$. The same trend appears in the induced magnetization, where the maximum of $\operatorname{Im}\delta\chi_+$ shifts to lower frequency when the correction is normalized by $|\operatorname{Im}\chi_+^{\rm N}|$. Increasing the temperature mainly fills in the minimum: the power ratio at its lowest point rises from $0.52$ to $0.63$ and $0.77$ over the three temperatures shown, with little change in its position.

The current decomposition in Fig.~\ref{fig:fourpanelpreview}(c) connects this suppression to the response of the subgap states. Spin-dependent reflection transfers spin directly across the interface. A spin flip involving the central subgap peak also changes the quasiparticle spin distribution and the triplet correlations between amplitudes that traverse the same path in opposite directions in real space. Near the power minimum, the resulting spectral current opposes the kinetic current. Spin flips from the edge of the peak into its center and from the center to the opposite edge both contribute to this backflow. The role of electron--hole coherence can be seen in the boundary source $j_1^R$ in Eq.~\eqref{si:tboundary} of the Supplemental Material. Writing $r_\ell=f_\ell/(1+g_\ell)$ for the coherence amplitude at either end of a transition, the source contains a coherent sum whose squared magnitude is
\begin{equation}\label{main:coherent-source-weight}
\begin{aligned}
 \left|e^{i\phi/2}r_f+e^{-i\phi/2}r_i\right|^2
 &=|r_f|^2+|r_i|^2\\
 &\quad+2\operatorname{Re}\!\left(e^{i\phi}r_fr_i^*\right).
\end{aligned}
\end{equation}
Even when one end reaches the continuum, the subgap amplitude still contributes to the source. The direction of the spectral current follows from its signed weight in Eq.~\eqref{main:currentkernel},
\begin{equation}\label{main:spectral-current-weight}
\begin{aligned}
 w_{\rm sp}(E_i,E_f) &\propto -\bigl[n_F(E_i)-n_F(E_f)\bigr]\\
 &\quad\times\operatorname{Re}\!\left[\mathcal C^R(0,0)(j_1^R)^2\right].
\end{aligned}
\end{equation}
At the frequency of Fig.~\ref{fig:kernel}(d), a spin flip from the lower continuum into the center of the peak still reinforces the backflow. The marked transition ending just above the center carries spectral current in the direction of injection. Its symmetry partner, from the peak to the upper continuum, has the same positive weight. Together these two transitions partially offset the negative spectral current from other energies, weakening the net backflow.

At constant energy-relaxation rate, $W(T)/W(T_c)$ in Fig.~3(d) of Ref.~\cite{ojajarvi2021battery} equals the power ratio with the same reference. We normalize to the normal film at the same $T$. Their maximum near $\hbar\Omega\simeq 2h_0$ is consistent with resonant spin flips of thermally excited quasiparticles across the exchange splitting. In our film, spin flips within the proximity-induced subgap peak drive a triplet spin current back toward the magnet. Near the power minimum, this backflow slightly exceeds the forward kinetic contribution and reduces the net power transferred to the superconductor.

At $\hbar\Omega/\Delta_0=0.34$, cooling shifts the resonance to higher field and narrows the line [Fig.~\ref{fig:fourpanelpreview}(b)]. For a narrow resonance, the quality factor is $Q\simeq\Omega_{\rm FMR}/(|\partial\Omega_{\rm FMR}/\partial H_0|\,\Delta H)$. In the small-cone regime, both the power transferred at a given cone angle and the interfacial contribution to the field-swept linewidth are proportional to $-\operatorname{Re}\chi_{J,+}$ at fixed $\Omega$. The power ratio in Fig.~\ref{fig:fourpanelpreview}(a) therefore gives, in this regime, the fraction of the normal-state spin-pumping linewidth retained by the superconducting film. The intrinsic Gilbert contribution in Eq.~\eqref{main:fmrlinewidth} remains present at all three temperatures, so the fractional narrowing of the measured line is smaller than the fractional reduction in transferred power.

\section{Conclusion}
We have shown that magnon-driven spin flips within the central subgap peak generate a triplet spin current back toward the magnet, reducing the net power transferred to the superconductor. The strongest fractional suppression of spin pumping occurs below the peaks in the magnetization and spin-current responses. Cooling deepens the minimum in the superconducting-to-normal power ratio with little change in its frequency. We predict the same trend in the spin-pumping contribution to the ferromagnetic resonance linewidth.

\section*{Supplemental Material}
The Supplemental Material~\cite{supplemental} gives the pairing parameters, matrix conventions, rotating-frame formulation, full reflection boundary condition, self-consistency, observable normalization, and the derivation of Eq.~\eqref{main:pairresponse}.

\section*{Funding}
Authors acknowledge the support of the Russian Science Foundation through Grant No.~23-72-00018.

\clearpage
\setcounter{section}{0}
\setcounter{subsection}{0}
\setcounter{equation}{0}
\setcounter{figure}{0}
\setcounter{table}{0}
\setcounter{page}{1}
\makeatletter
\let\@abstract\@empty
\makeatother
\renewcommand{\thesection}{S\arabic{section}}
\renewcommand{\theequation}{S\arabic{equation}}
\renewcommand{\thefigure}{S\arabic{figure}}
\renewcommand{\thepage}{S\arabic{page}}

\lat
\selectlanguage{english}
\title{Supplemental Material to\\Magnon-driven spin-flip transitions\\in a ferromagnetic insulator/superconductor hybrid}
\rtitle{Supplemental Material}
\author{Yaroslav V. Turkin, Pavel L. Alekseev, Nataliya G. Pugach}
\rauthor{Y. V. Turkin, P. L. Alekseev, N. G. Pugach}
\address{HSE University, Moscow 101000, Russia}
\maketitle
\thispagestyle{plain}
\raggedbottom
\linespread{1}\selectfont
\setlength{\abovedisplayskip}{4pt plus 2pt minus 1pt}
\setlength{\belowdisplayskip}{4pt plus 2pt minus 1pt}
\setlength{\abovedisplayshortskip}{0pt plus 2pt}
\setlength{\belowdisplayshortskip}{3pt plus 2pt minus 1pt}

\section{Conventions and rotating-frame model}\label{si:model}
In the Nambu basis of the main text,
\begin{equation}\label{si:matrices}
\begin{aligned}
 \hat\tau_3&=\operatorname{diag}(1_2,-1_2),\\
 \hat\sigma_a&=\operatorname{diag}(\sigma_a,-\sigma_a^*),\qquad
 \hat\Delta=\begin{pmatrix}0&\Delta\ii\sigma_y\\\Delta^*\ii\sigma_y&0\end{pmatrix}.
\end{aligned}
\end{equation}
Hats denote Nambu--spin matrices; checks also include Keldysh space. The unit-normalized propagators satisfy
\begin{equation}\label{si:normalization}
\begin{gathered}
 \check g=\begin{pmatrix}\hat g^R&\hat g^K\\0&\hat g^A\end{pmatrix},\qquad
 \check g\circ\check g=\delta(t_1-t_2)\check1,\\
 \hat g^K=\hat g^R\circ\hat h-\hat h\circ\hat g^A,
\end{gathered}
\end{equation}
where $(A\circ B)(t_1,t_2)=\int dt\,A(t_1,t)B(t,t_2)$. For stationary kernels in the rotating frame we use $A'(E)=\int d\tau\, e^{\ii E\tau/\hbar} A'(\tau)$ with inverse measure $dE/(2\pi\hbar)$. The Keldysh block of Eq.~\eqref{main:usadelrf} gives~\cite{ouassou2018voltage}
\begin{equation}\label{si:eq:kinetic}
\begin{aligned}
 0={}&\hbar D\partial_z\!\left(
 \hat g^{\prime R}\partial_z\hat g^{\prime K}
 +\hat g^{\prime K}\partial_z\hat g^{\prime A}\right)\\
 &+\ii\bigl(\hat{\mathcal H}^{\prime R}\hat g^{\prime K}
 +\hat{\mathcal H}^{\prime K}\hat g^{\prime A}\bigr)\\
 &-\ii\bigl(\hat g^{\prime R}\hat{\mathcal H}^{\prime K}
 +\hat g^{\prime K}\hat{\mathcal H}^{\prime A}\bigr).
\end{aligned}
\end{equation}
For fixed $\hat g^{\prime R,A}$ this equation is linear in $\hat h'$ and satisfies the Keldysh boundary conditions of Sec.~\ref{si:boundary}. We use $g_L=2.00232$, $\lambda=0.2113805984$, $E_D=100k_BT_{c0}$ and $\Gamma=2.60427\times10^{-25}\,\mathrm J\simeq0.0089\Delta_0$, with $\Delta_0=E_D/\cosh(1/\lambda)$ for the ideal bulk reference. The response scales as $1/M_s$ and is plotted for $M_s=10^3\,\mathrm{A\,m^{-1}}$.

\section{Reflection boundary and self-consistency}\label{si:boundary}
For equally weighted, fully reflecting channels with a common spin axis and mixing angle $\phi$, the boundary condition~\cite{eschrig2015general} for the matrices $G,K$ defined in the main text ($G^2=K^2=1$) reads
\begin{equation}\label{si:fullboundary}
 \left.\check g'\partial_z\check g'\right|_0
 =\eta\mathcal B_\phi[G,K]=\eta A_L^{-1}BA_R^{-1},
\end{equation}
\begin{equation}\label{si:boundarymatrices}
\begin{aligned}
 Q&=GKG-K,\\
 A_L&=1-\frac{\ii\sin\phi}{4}Q
 +\frac{\sin^2(\phi/2)}{2}(GKGK-1),\\
 A_R&=1-\frac{\ii\sin\phi}{4}Q
 +\frac{\sin^2(\phi/2)}{2}(KGKG-1),\\
 B&=-\ii\sin\phi[K,G]+\sin^2(\phi/2)[KGK,G].
\end{aligned}
\end{equation}
The prefactor $\eta$ is defined in the main text. The derivative points into the film and $\partial_z\check g'(d_S)=0$. In the laboratory frame the products and inverses in Eq.~\eqref{si:fullboundary} are convolutions, with $K(t_1,t_2)=K(t_1)\delta(t_1-t_2)$.

With the matrix convention in Eq.~\eqref{si:matrices}, self-consistency requires
\begin{equation}\label{si:gap}
 \Delta(z)=\frac{\lambda}{8}\int_{-E_D}^{E_D}dE\,
 [g^{\prime K}_{14}(z,E)-g^{\prime K}_{23}(z,E)].
\end{equation}
At each drive frequency the nonequilibrium $\hat g^{\prime K}$ fixes the stationary profile $\Delta(z,f)$. Axial symmetry makes its leading change with tilt quadratic in $\theta$.

\section{Observable normalization}\label{si:observables}
In Eq.~\eqref{main:transverse} the harmonics $\pm\Omega$ give twice the real part of the positive-frequency contribution. For the $e^{-\ii\Omega t}$ convention, $\delta M_{y,\Omega}=M_s\sin\theta$ and $\delta M_{z,\Omega}=\ii\delta M_{y,\Omega}$. We evaluate $\chi_+$ at $z=0$ on the SC side with identical drive, reservoir, temperature and interface parameters for the normal reference. The trace excludes the static Pauli background.

\section{Perturbation theory of the transverse response}\label{si:linear}

\textit{Linearization about the collinear film.}
We expand in the cone angle at fixed $\Omega$, retaining full static spin mixing. For the transition map, we hold the driven gap profile $\Delta(z,f)$ fixed at each frequency. Axial symmetry excludes a singlet gap correction at first order in the tilt. We use the laboratory representation of the same reflection condition as in Sec.~\ref{si:boundary}. A prime on a matrix denotes the rotating frame of the main text. For the spin algebra only, we quantize spin along $x$ and time-reverse the hole spin basis. In this representation $\hat\tau_3=\tau_3\otimes\sigma_0$ and $\hat\sigma_a=\tau_0\otimes\sigma_a$, where $\tau_\mu$ and $\sigma_\mu$ are Nambu and spin matrices. We transform the spin observable in the same way. All corrections below are per unit tilt.

\textit{An instantaneous reflection in the two-energy representation.}
In the laboratory frame the counterpart of $\hat\kappa'$ in Sec.~\ref{si:boundary} is $\hat\kappa(t)=\hat\tau_3\bm M(t)\cdot\hat{\bm\sigma}/M_s$. With $K(t)={\rm diag}(\hat\kappa(t),\hat\kappa(t))$ and $G(t_1,t_2)=\check g(0;t_1,t_2)$, the time kernel of reflection is $K(t_1)\delta(t_1-t_2)$. Inserting it in the convolution of Eq.~\eqref{si:normalization} gives
\begin{equation}\label{si:endpoint}
\begin{aligned}
 (K\circ G)(t_1,t_2)&=K(t_1)G(t_1,t_2),\\
 (G\circ K)(t_1,t_2)&=G(t_1,t_2)K(t_2).
\end{aligned}
\end{equation}
It is the reflection that occurs at a single time. The incident superconducting Green function still depends on both times, so the commutator samples the magnetization at opposite ends of its time interval.

With the sign convention of Sec.~\ref{si:model}, the full transform and its product rule are
\begin{equation}\label{si:twoenergy}
\begin{aligned}
 G(\epsilon,\epsilon')&=\int dt_1\,dt_2\,
 e^{\ii(\epsilon t_1-\epsilon't_2)/\hbar}G(t_1,t_2),\\
 (K\circ G)(\epsilon,\epsilon')&=
 \int\frac{d\epsilon''}{2\pi\hbar}\,
 K(\epsilon,\epsilon'')G(\epsilon'',\epsilon').
\end{aligned}
\end{equation}
The stationary kernel carries $2\pi\hbar\,\delta(\epsilon-\epsilon')G_0(\epsilon)$. The positive harmonic $\delta K_\Omega e^{-\ii\Omega t}$ of the instantaneous vertex instead carries $2\pi\hbar\,\delta(\epsilon-\epsilon'-\hbar\Omega)\delta K_\Omega$. Its matrix coefficient is independent of energy for the reflection model of Sec.~\ref{si:boundary}. Removing this common delta function, put $E=(\epsilon+\epsilon')/2$, $E_f=E+\hbar\Omega/2$ and $E_i=E-\hbar\Omega/2$. Equation~\eqref{si:twoenergy} then gives
\begin{equation}\label{si:freqendpoint}
\begin{aligned}
 (\delta K\circ G_0)_\Omega(E)&=\delta K_\Omega\,G_0(E_i),\\
 (G_0\circ\delta K)_\Omega(E)&=G_0(E_f)\,\delta K_\Omega .
\end{aligned}
\end{equation}
Equivalently, with $t=(t_1+t_2)/2$ and $\tau=t_1-t_2$, the two endpoint phases are $e^{-\ii\Omega t}e^{\mp\ii\Omega\tau/2}$. Fourier transformation in $\tau$ produces exactly the shifts above at any $\Omega$.

For our positive harmonic $\delta K_\Omega={\rm diag}(\delta\hat\kappa_\Omega,\delta\hat\kappa_\Omega)$, where $\delta\hat\kappa_\Omega=\tau_3\otimes s_+$ and $s_+=(\sigma_y+\ii\sigma_z)/2=|+x\rangle\langle-x|$ in the spinor phase convention of the main text. Here $|+x\rangle$ and $|-x\rangle$ denote spin up and spin down along $x$, respectively. Since $\sigma_xs_+=s_+$ and $s_+\sigma_x=-s_+$, Eq.~\eqref{si:freqendpoint} picks the spin state $(+x,E_f)$ on the left and $(-x,E_i)$ on the right. The rotation of the main text gives the same pair: $K'$ is static, and at the common rotating-frame energy $E$ the two diagonal blocks of the rotating-frame Hamiltonian carry $E_f$ and $E_i$, respectively.

We parametrize the two-energy normalization by a generator $\check W$ following the Keldysh construction of Ref.~\cite{feigelman2000keldysh}. With our normalization,
\begin{equation}\label{si:tgauge}
\begin{aligned}
 \check g_{0,f}\delta\check g+\delta\check g\,\check g_{0,i}&=0,\qquad
 \check W=\tfrac12\check g_{0,f}\delta\check g,\\
 \delta\check g&=\check g_{0,f}\check W-\check W\check g_{0,i}.
\end{aligned}
\end{equation}
For $a=i,f$, the collinear retarded Nambu block on the selected spin state is $g_a\tau_3+f_a i\tau_2$, with $g_a^2-f_a^2=1$. In the real-gap gauge its advanced partner is $-g_a^*\tau_3-f_a^* i\tau_2$. In the retarded commutator of Eq.~\eqref{si:freqendpoint}, the coefficient of the common spin factor $s_+$ is
\[
 \begin{aligned} &\tau_3(g_i\tau_3+f_i\ii\tau_2)-(g_f\tau_3+f_f\ii\tau_2)\tau_3\\
 &\quad=(g_i-g_f)\tau_0+(f_i+f_f)\tau_1 .\end{aligned}
\]
The inverse in the reflection current contributes in the same $\tau_0,\tau_1$ sector, as shown below. Multiplication by the left collinear block takes these flux components into the $\tau_3,i\tau_2$ sector of the retarded correction. The linearized bulk equation preserves this sector. The complementary components obey homogeneous boundary conditions at both surfaces and vanish in the causal driven solution.

\textit{One amplitude in each sector.}
Write $g_a=\cosh\alpha_a$ and $f_a=\sinh\alpha_a$, with the complex angles continued on the retarded branches. 

In the retarded sector the normalization in Eq.~\eqref{si:tgauge} fixes the ratio of the $\tau_3$ and $i\tau_2$ coefficients. For the distribution we use $\hat g^K=\hat g^R\circ\hat h-\hat h\circ\hat g^A$ from Eq.~\eqref{si:normalization} and choose the representative satisfying $\hat g_f^R\delta\hat h+\delta\hat h\,\hat g_i^A=0$. The right leg now carries the advanced function. The two normalized forms are
\begin{equation}\label{si:tblocks}
\begin{aligned}
 \delta\hat g_\perp^R
 &= f_{1,\perp}^R\\[-2pt] &\quad\times(\tau_3\sinh\tfrac{\alpha_f+\alpha_i}{2}+i\tau_2\cosh\tfrac{\alpha_f+\alpha_i}{2})\otimes s_+,\\
 \delta\hat h_\perp
 &= (h_f-h_i)h_{1,\perp}\\[-2pt] &\quad\times(\tau_0\cosh\tfrac{\alpha_f-\alpha_i^*}{2}-\tau_1\sinh\tfrac{\alpha_f-\alpha_i^*}{2})\otimes s_+ .
\end{aligned}
\end{equation}
Here $h_a=\tanh(E_a/2k_BT)$. The occupation difference is taken out of $h_{1,\perp}$ and its source. To see its origin, the equilibrium Keldysh rotation on leg $a$ is $u_a=\left(\begin{smallmatrix}1&h_a\\0&-1\end{smallmatrix}\right)$. The upper-right block of $u_f\,{\rm diag}(\delta\hat\kappa_\Omega,\delta\hat\kappa_\Omega)\,u_i$ is $(h_i-h_f)\delta\hat\kappa_\Omega$. In the same basis the upper-right correction is $-(\hat g_f^R\delta\hat h_\perp-\delta\hat h_\perp\hat g_i^A)$, which fixes the sign for the physical distribution.

\textit{Propagation through the film.}
Insert Eq.~\eqref{si:tblocks} into the linearized Usadel flux in Eq.~\eqref{main:linear}. The derivatives act on the amplitudes and on the collinear Nambu matrices. Using $\partial_z g_a=f_a\partial_z\alpha_a$, $\partial_z f_a=g_a\partial_z\alpha_a$ and the stationary equation
\[
 \hbar D\partial_z^2\alpha_a+2\ii[(E_a+\ii\Gamma)f_a-\Delta g_a]=0,
\]
we eliminate the second derivatives of the angles. The two surviving entries of each Nambu equation give $\partial_z^2u=k^2u$, with $(u,k^2)=(f_{1,\perp}^R,k_R^2)$ or $(h_{1,\perp},k_h^2)$. In terms of the stationary functions,
\begin{equation}\label{si:tbulk}
\begin{aligned}
 k_R^2={}&-\frac{\ii}{\hbar D}\big[(E_f+\ii\Gamma)g_f+(E_i+\ii\Gamma)g_i\\
 &\hspace{42pt}-\Delta(f_f+f_i)\big]
 +\tfrac14[\partial_z(\alpha_f-\alpha_i)]^2,\\
 k_h^2={}&-\frac{\ii}{\hbar D}\big[(E_f+\ii\Gamma)g_f-(E_i-\ii\Gamma)g_i^*\\
 &\hspace{42pt}-\Delta(f_f-f_i^*)\big]
 +\tfrac14[\partial_z(\alpha_f-\alpha_i^*)]^2 .
\end{aligned}
\end{equation}
The gradient terms are complex squares. For a uniform normal film, $Dk_h^2=2\Gamma/\hbar-i\Omega$, the spin-diffusion result for the reservoir used here.

\textit{Sources from spin-dependent reflection.}
We now apply Eq.~\eqref{si:fullboundary} at the pair $(E_f,E_i)$. In the following products the subscript $f$ or $i$ denotes the stationary factor at that endpoint, and $\delta$ denotes the coefficient of the positive harmonic. For any two factors the variation is $\delta(A\circ B)=A_f\delta B+\delta A\,B_i$. In particular, varying $A\circ A^{-1}=1$ gives $\delta(A^{-1})=-A_f^{-1}\delta A\,A_i^{-1}$. Applied to the $A_L,B,A_R$ of Sec.~\ref{si:boundary}, these rules differentiate both inverses as well as the numerator.

For $G^2=K^2=1$ the same reflection functional has the shorter form $\eta\mathcal B_\phi=2\eta A^{-1}[K,G]$, with $A=\{K,G\}/2+\ii c\,1$ and $c=\cot(\phi/2)$. Here products stand for the convolutions in Sec.~\ref{si:boundary} before transformation. At fixed $G_0$, Eq.~\eqref{si:freqendpoint} gives
\begin{equation}\label{si:tiltderiv}
\begin{aligned}
 \delta_K[K,G]&=\delta K_\Omega G_i-G_f\delta K_\Omega,\\
 \delta_K A&=(\delta K_\Omega G_i+G_f\delta K_\Omega)/2,\\
 \delta_K(\eta\mathcal B_\phi)&=2\eta A_f^{-1}\big[\delta_K[K,G]\\
 &\hspace{18pt}-\delta_K A\, A_i^{-1}[K_0,G_i]\big].
\end{aligned}
\end{equation}
Here $G_a=\check g_0(0,E_a)$ for $a=i,f$, and $K_0$ is the vertex for $\bm M=M_s\bm e_x$. In the retarded spin-flip block $A_f=g_f+\ii c$, $A_i=-g_i+\ii c$, and $[K_0,G_i]=-2f_i\tau_1$ on the initial spin state. Suppressing $s_+$, the coefficients of $\tau_0,\tau_1$ in $\delta_K A$ are $(g_i+g_f)/2$ and $(f_i-f_f)/2$. Thus the last term of Eq.~\eqref{si:tiltderiv} contributes even though $\delta K_\Omega$ itself has no energy dependence.

The boundary also responds to $\delta G=\delta\check g_\perp(0;E_f,E_i)$. At fixed $K_0$, insert $\delta_G[K,G]=K_0\delta G-\delta G K_0$ and $\delta_G A=(K_0\delta G+\delta G K_0)/2$ in the last line of Eq.~\eqref{si:tiltderiv} in place of the tilt variations. The complete matching condition is
\begin{equation}\label{si:fluxmatching}
\begin{aligned}
 \big[\check g_{0,f}\partial_z\delta\check g_\perp
 +\delta\check g_\perp\partial_z\check g_{0,i}\big]_{0}
 ={}&\delta_K(\eta\mathcal B_\phi)\\[-2pt]
 &+\delta_G(\eta\mathcal B_\phi).
\end{aligned}
\end{equation}
In the retarded block, inserting Eq.~\eqref{si:tblocks} on the left gives a term proportional to $\partial_z f_{1,\perp}^R$ and terms proportional to $f_{1,\perp}^R$ from the stationary gradients. Match the former to the tilt source and collect the latter with $\delta_G(\eta\mathcal B_\phi)$ to obtain the coefficient $b^R$. For the kinetic block use $(-g_i^*,-f_i^*)$ on the right leg and remove the occupation factor as in Eq.~\eqref{si:tblocks}. The same matching then gives $j_1^h$ and $b^h$. With the derivative pointing into the superconductor, the result is
\[
\begin{aligned}
 (\partial_z-b^R) f_{1,\perp}^R|_0&=j_1^R,\qquad
 \partial_z f_{1,\perp}^R|_{d_S}=0,\\
 (\partial_z-b^h)h_{1,\perp}|_0&=j_1^h,\qquad
 \partial_z h_{1,\perp}|_{d_S}=0 .
\end{aligned}
\]
Writing $D_R=(g_f+\ii c)(-g_i+\ii c)$ and $D_h=(g_f+\ii c)(g_i^*+\ii c)$ for the two interfacial denominators gives
\begin{equation}\label{si:tboundary}
\begin{aligned}
 j_1^R &=\frac{4\eta}{D_R}
   \left[\ii c\sinh\tfrac{\alpha_f+\alpha_i}{2}
            -\sinh\tfrac{\alpha_f-\alpha_i}{2}\right],\\
 j_1^h &=-\frac{2\eta}{D_h}
   \left[\cosh\tfrac{\alpha_f-\alpha_i^*}{2}
          +\ii c\cosh\tfrac{\alpha_f+\alpha_i^*}{2}\right],\\
 b^R &=\frac{2\eta}{D_R}
   [1-\cosh(\alpha_f-\alpha_i)+\ii c(g_f-g_i)],\\
 b^h &=\frac{2\eta}{D_h}
   [1+\cosh(\alpha_f-\alpha_i^*)+\ii c(g_f+g_i^*)].
\end{aligned}
\end{equation}
All entries in Eq.~\eqref{si:tboundary} are evaluated on the superconducting side at $z=0$.

Following the separation of spectral and kinetic propagation in Ref.~\cite{tikhonov2018microwaves}, we define the retarded cooperon $\mathcal C^R$ and spin diffuson $\mathcal D$ as the inverses of $-\partial_z^2+k_R^2$ and $-\partial_z^2+k_h^2$ with the homogeneous boundary conditions of Eqs.~\eqref{main:scalar} and \eqref{main:linearboundary}. For either channel, take the solution $\psi$ of $\partial_z^2\psi=k^2(z)\psi$ with $\psi(d_S)=1$, $\partial_z\psi(d_S)=0$. The Green function with $z'\to0^+$ is $\psi(z)/[b\psi(0)-\partial_z\psi(0)]$. Its derivative at zero minus $b$ times its value there equals $-1$. The driven amplitudes are therefore
\begin{equation}\label{si:tprop}
\begin{aligned}
 f_{1,\perp}^R(z)&=-\mathcal C^R(z,0)j_1^R,\\
 h_{1,\perp}(z)&=-\mathcal D(z,0)j_1^h.
\end{aligned}
\end{equation}
Together with Eq.~\eqref{si:tblocks}, this gives the full Nambu--spin corrections in Eq.~\eqref{main:amplitudes}. For constant $k$, the interfacial Green function reduces to $[b+k\tanh(kd_S)]^{-1}$.

\begin{figure*}[t]
\centering
\includegraphics[width=160mm]{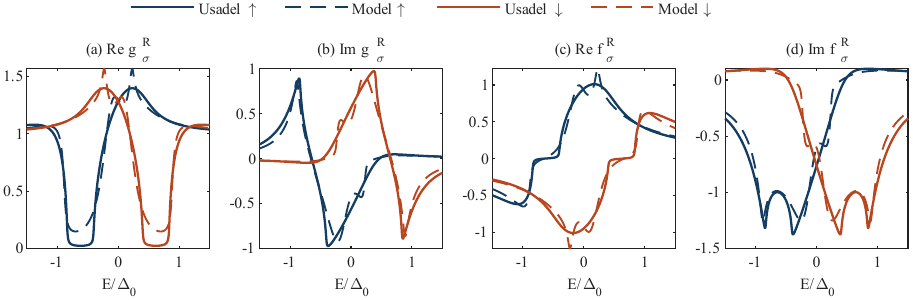}
\caption{Fig.~\thefigure. Stationary retarded Green function at the FMI/SC interface for $T/T_{c0}=0.40$, $\phi=0.075$ and zero precession frequency. Solid curves show the numerical Usadel solution and dashed curves the phenomenological model. The arrows denote spin along and opposite to the stationary FMI magnetization. (a,b) Normal components. (c,d) Anomalous components in the real-gap gauge.}
\label{si:g0comparison}
\end{figure*}

\textit{From the distribution matrix to the spin trace.}
Linearizing Eq.~\eqref{si:normalization} at the two energies $E_i$ and $E_f$ gives
\begin{equation}\label{si:kelpert}
\begin{aligned}
 \delta\hat g_\perp^K={}& h_i\,\delta\hat g_\perp^R-h_f\,\delta\hat g_\perp^A\\
 &+\hat g_{0,f}^R\,\delta\hat h_\perp-\delta\hat h_\perp\,\hat g_{0,i}^A .
\end{aligned}
\end{equation}
The kinetic part of Eq.~\eqref{si:kelpert} is $\hat g_f^R\delta\hat h_\perp-\delta\hat h_\perp\hat g_i^A=2\hat g_f^R\delta\hat h_\perp$ in the chosen representative. Its $\tau_3$ coefficient contains $g_f\cosh[(\alpha_f-\alpha_i^*)/2]-f_f\sinh[(\alpha_f-\alpha_i^*)/2]=\cosh[(\alpha_f+\alpha_i^*)/2]$. Thus the half-difference in the distribution becomes a half-sum in the magnetization. At $z=0$ let $A_M=f_{1,\perp}^R\sinh[(\alpha_f+\alpha_i)/2]$ and $B_M=(h_f-h_i)h_{1,\perp}\cosh[(\alpha_f+\alpha_i^*)/2]$. Including the advanced spectral term, Eq.~\eqref{main:transverse} gives
\[
 \chi_+^{(1)}=\frac{g_L\mu_B N_0}{4M_s}\int dE\,
 [h_i A_M+h_f A_M^*+2 B_M] .
\]
Since $\operatorname{Im}(h_i A_M+h_f A_M^*)=-(h_f-h_i)\operatorname{Im}A_M$, both terms have the same occupation factor $h_f-h_i=2[n_F(E_i)-n_F(E_f)]$. Inserting Eq.~\eqref{si:tprop} gives the kernel at the interface,
\[
\begin{aligned}
 K_{M,S}=\frac{g_L\mu_BN_0}{2M_s}\operatorname{Im}\big[&
 \sinh\tfrac{\alpha_f+\alpha_i}{2}\,\mathcal C^R(0,0)j_1^R\\
 &-2\cosh\tfrac{\alpha_f+\alpha_i^*}{2}\,\mathcal D(0,0)j_1^h\big].
\end{aligned}
\]
In the normal reference $\alpha_f=\alpha_i=0$ and $j_1^R=0$, so only the diffuson term contributes. Subtracting that reference and integrating over $E_i$ gives Eq.~\eqref{main:pairresponse}. Figure~\ref{fig:kernel}(b) shows the signed integrand for each spin-flip transition. We solve the same transverse equations with either the driven $8^\circ$ or the zero-drive gap profile. Integrating the signed weight in Fig.~\ref{fig:kernel}(b) over the full energy grid, its positive and negative parts give $(5.19,-0.19)\times10^{-4}$ at 37.5~GHz and $(5.29,-1.84)\times10^{-4}$ at 54~GHz.

\section{Accuracy of the stationary spectral model}\label{si:g0fit}
The interface spectrum in Fig.~\ref{si:g0comparison} was calculated on 241 spatial nodes across the 100~nm Al film using the archived self-consistent gap profile.

Giil and Linder model odd-frequency triplet pairing through an energy-dependent anomalous amplitude [Eq.~(41) of Ref.~\cite{giil2022models}]. For our interface fit we parametrize the stationary spectrum through spin-resolved Riccati amplitudes $r_\sigma$, with $\sigma=\pm1$ along the stationary magnetization. In the time-reversed hole basis of Sec.~\ref{si:linear}, the retarded Nambu block is
\begin{equation}\label{si:g0riccati}
 \hat g_{0,\sigma}^R=
 \frac{1}{1-r_\sigma^2}
 \begin{pmatrix}1+r_\sigma^2&2r_\sigma\\-2r_\sigma&-1-r_\sigma^2\end{pmatrix}.
\end{equation}
The first row gives $(g_\sigma^R,f_\sigma^R)$ with $(g_\sigma^R)^2-(f_\sigma^R)^2=1$ to all orders in $r_\sigma$. For the proximity-modified spectrum we use
\begin{equation}\label{si:twoedge}
 r_\sigma=\frac{\rho e^{i\sigma\beta}\Delta_*}
 {z_\sigma+\sqrt{z_\sigma-\Delta_*}\sqrt{z_\sigma+\Delta_*}}
 \frac{E-\sigma E_p+i\kappa_1}{E-\sigma E_p+i\kappa_2}.
\end{equation}
Here $z_\sigma=E+\sigma h_*+i\Gamma_*$, all energies in Eq.~\eqref{si:twoedge} are in units of $\Delta_0$, and the square roots are on the retarded branch. 

For Fig.~\ref{si:g0comparison} the drive is off, so the equilibrium distribution is $\hat h_0=h_0(E)\hat 1$, with $h_0(E)=\tanh[E/(2k_BT)]$ in physical energy units. Advanced conjugation and Eq.~\eqref{si:normalization} give
\begin{equation}\label{si:g0keldysh}
\begin{aligned}
 \hat g_{0,\sigma}^A&=-\tau_3(\hat g_{0,\sigma}^R)^\dagger\tau_3,\\
 \hat g_{0,\sigma}^K&=(\hat g_{0,\sigma}^R-\hat g_{0,\sigma}^A)h_0(E).
\end{aligned}
\end{equation}
Under precession the kinetic equation supplies the transverse distribution entering $\delta\hat g^K$ in Eq.~\eqref{si:kelpert}.

The fit gives $\rho=0.999999$, $\beta=0.40044$, $h_*=0.32175$, $\Delta_*=0.55729$, $\Gamma_*=0.02288$, $E_p=0.06436$, $\kappa_1=0.19222$, and $\kappa_2=0.40199$. We fitted the four complex Pauli coefficients $g_{\alpha j}$ of the normal electron block ($\alpha=s,tx,ty,tz$) by minimizing
\[
 \sum_{j,\alpha} w_j
 \big|g_{\alpha j}^{\mathrm{model}}-g_{\alpha j}^{\mathrm{Usadel}}\big|^2
\]
with trapezoidal weights $w_j$ on the original grid over $|E_j|\leq3\Delta_0$. We retained the smallest residual from 18 initial parameter sets. Panels (c,d) then test the predicted $f_\sigma^R$ without further adjustment.

The model reproduces the spin-dependent shoulders and the sign reversal of $\operatorname{Re}f_\sigma^R$, but underestimates the depth of the minima in $\operatorname{Re}g_\sigma^R$. The model also smooths the two minima in $\operatorname{Im}f_\sigma^R$ for each spin. Over $|E|\leq3\Delta_0$, the relative RMS deviations are $7.72\%$ for $g_\sigma^R$ and $11.92\%$ for $f_\sigma^R$, summed over both spins. For the full retarded matrix the relative deviation is $9.15\%$, evaluated as
\[
 \left(\frac{\int dE\,\|\hat g_{0,\mathrm{model}}^R-\hat g_{0,\mathrm{Usadel}}^R\|_F^2}
 {\int dE\,\|\hat g_{0,\mathrm{Usadel}}^R\|_F^2}\right)^{1/2}.
\]
Here $\|\cdot\|_F$ is the Frobenius norm in Nambu--spin space.

\end{document}